\documentclass[twocol]{ametsocV6.2}

\usepackage[T1]{fontenc}

\usepackage[uncertainty-mode=separate]{siunitx}
\usepackage{tikz}
\usetikzlibrary{matrix, shapes, arrows, arrows.meta, positioning, calc}

\usepackage{booktabs}

\usepackage{blindtext}
\usepackage{enumitem}

\colorlet{myred}{red!80!black}
\colorlet{myblue}{blue!80!black}
\colorlet{mygreen}{green!60!black}
\colorlet{myorange}{orange!70!red!60!black}
\colorlet{mydarkred}{red!30!black}
\colorlet{mydarkblue}{blue!40!black}
\colorlet{mydarkgreen}{green!30!black}
\colorlet{fillgreen}{mygreen!25}
\colorlet{drawgreen}{mygreen!30!black}
\colorlet{fillblue}{myblue!20}
\colorlet{drawblue}{myblue!30!black}
\colorlet{fillred}{myred!20}
\colorlet{drawred}{myred!30!black}

\usepackage[capitalise]{cleveref}

\makeatletter
\renewcommand\p@subsection{\thesection}
\renewcommand\p@subsubsection{\thesection\thesubsection}
\makeatother

\title{Machine-learning-based thunderstorm guidance from NWP: Quantification of the benefit of convection-permitting simulations}

\authors{Kianusch Vahid Yousefnia,\aff{a}\correspondingauthor{Kianusch Vahid Yousefnia, kianusch.vahidyousefnia@dlr.de}
Guido Schröder,\aff{b}
Manuel Baumgartner,\aff{b}
Cristina Primo Ramos,\aff{b}
and Tobias Bölle\aff{a}
}

\affiliation{\aff{a}{Deutsches Zentrum für Luft- und Raumfahrt, Institut für Physik der Atmosphäre, Oberpfaffenhofen, Germany}\\
\aff{b}{Deutscher Wetterdienst, Offenbach, Germany}
}

\abstract{Convection-permitting ensembles are expected to provide better thunderstorm guidance than convection-parameterizing ensembles, but their computational cost limits domain and ensemble sizes. We investigate whether machine-learning (ML) postprocessing changes the relative value of the two model types for hourly lightning forecasts up to \SI{48}{\hour}. We compare forecasts over Central Europe from the convection-permitting ICON-D2-EPS (\SI{2}{\kilo\meter}, 20 members) and the convection-parameterizing ICON-EU-EPS (\SI{13}{\kilo\meter}, 40 members) of the German Meteorological Service, initialized daily in summer 2025. Each ensemble is postprocessed with a neural network that infers the probability of lightning from vertical profiles of NWP state variables, and with a neighborhood method based on the Lightning Potential Index (LPI). For ICON-D2-EPS, we use an existing ML model; for ICON-EU-EPS, we train SALAMA-EU on ICON-DREAM reanalysis. All systems predict lightning within \SI{15}{\kilo\meter} and \SI{1}{\hour} observed by the ground-based LINET network. When its member-wise output is averaged over the ensemble, SALAMA-EU retains its reanalysis skill in terms of resolution, and a saliency analysis indicates physically plausible patterns. With LPI-based guidance, the convection-permitting ensemble is more skillful at nearly all forecast hours. With ML-based guidance, its advantage is limited to the first 18 forecast hours, after which both are equally skillful. This shift mainly results from SALAMA-EU clearly outperforming LPI-based ICON-EU-EPS guidance; from forecast hour 3 on, it is competitive with the LPI-based guidance from the convection-permitting ensemble. ML-based postprocessing can thus substantially change the relative value of convection-permitting and convection-parameterizing ensembles for thunderstorm guidance.}

\begin{document}
\maketitle

\sigstatement
Weather models that simulate thunderstorms explicitly need fine grids and are expensive, so they cover only small areas. Coarser models represent thunderstorms only through parameterizations but cover larger areas. We compare both types of models for predicting lightning over Germany up to two days ahead, translating their output into lightning probabilities either with machine learning or with a traditional method based on a neighborhood approach. We show in particular that, from forecast hour 3 on, the thunderstorm guidance produced via machine learning from the coarse simulations becomes similarly skillful as the fine-simulation guidance produced via the traditional method. Machine learning can thus make coarser models competitive for thunderstorm guidance over large areas.


\section{Introduction}
Lightning is the defining characteristic of thunderstorms and a major hazard in itself. It often also acts as a precursor to other convective hazards, such as large hail or severe winds, which may be modeled as conditioned on lightning occurrence \citep{radler2018, battaglioli2023}.

Guidance on the occurrence of lightning and thunderstorms (these terms will be used synonymously in this work) may be obtained from numerical weather prediction (NWP) \citep{sun2014}, in particular for forecast horizons of several hours to days, when the skill of observation-based nowcasting breaks down \citep{Wilson1998,Lin2005,Kober2012}.
Convection-permitting NWP models partially resolve convective dynamics and produce more realistic storm structures than coarser models in which deep convection is parameterized \citep{done2004,clark2016}. Combined with ensemble prediction, which samples the probability distribution of future atmospheric states, convection-permitting models have provided valuable probabilistic guidance for convective activity \citep[e.g.,][]{Clark2012,Schwartz2015,Hagelin2017}. Comparisons of convection-permitting and convection-parameterizing ensembles have demonstrated advantages of the former for convective hazards, not at the grid scale but at the mesoscale \citep{clark2009,robertslean2008,SchellanderGorgas2017,Cafaro2021}. On the other hand, the increase in spatial and temporal resolution inherent in convection-permitting models comes at considerable computational cost, hence the domain and ensemble sizes are typically smaller. Experimental global convection-permitting systems \citep{Schwartz2026} and machine-learning (ML) emulators of convection-allowing forecasts \citep{pathak2026} suggest that this cost is decreasing. For the time being, however, convection-parameterizing ensembles remain operationally relevant, especially when consistent thunderstorm guidance over large areas is needed, as in European air traffic management \citep{eurocontrol2024}.

Neither explicitly simulated nor parameterized convection provides a model variable that can directly be interpreted as the probability of lightning. Instead, thunderstorm occurrence is traditionally inferred from physically or empirically motivated surrogate variables. A traditional approach in convection-parameterizing models is to identify ``ingredients'' for convective initiation \citep{Doswell1996}, such as the presence of convective available potential energy and the absence of convective inhibition. If the NWP model provides a meaningful simulated radar reflectivity product, reflectivity exceeding a threshold may be used to infer ongoing convection \citep[e.g.,][]{Kain2008,Kober2012,Kerr2025}. As convection is not always associated with lightning, a more direct derived variable for lightning occurrence is given by the Lightning Potential Index (LPI), which processes the vertical profiles of hydrometeors and vertical velocity \citep{Yair2010}.

Once suitable NWP model variables have been chosen, probabilistic thunderstorm guidance is obtained by statistically postprocessing them into probabilities. A classical example is the surrogate-severe probability forecast framework \citep{sobash2011,sobash2016,schwartzsobash2017}: first, a model variable acting as a surrogate for thunderstorm occurrence is binarized by considering the exceedance of a given threshold. Then, this binary field is smoothed in space to obtain probabilities. Statistical models such as generalized additive models have also been used to map surrogate variables to probabilities \citep{simon2018,radler2018,battaglioli2023}. More recently, the mapping from surrogate variables to thunderstorm probabilities has been modeled with ML \citep[e.g.,][]{Sobash2020,Baumgartner2026}, resulting in more skillful guidance than with non-ML-based methods \citep{Ukkonen2019,sobashahijevych2025}.
Most recently, it was shown that skill can be increased even further by replacing physically motivated surrogates altogether and instead inferring thunderstorm occurrence directly from NWP state variables via deep neural networks \citep{vahidyousefnia2025,ehrensperger2025}.

NWP-based probabilistic thunderstorm forecasts becoming more skillful with ML-based postprocessing raises the question whether the ML-induced skill gain differs for convection-permitting and convection-parameterizing NWP. If so, ML would change the relative value of the two NWP types for thunderstorm forecasting. For daily forecasts of severe convective hazards (e.g., tornadoes, hail, and severe wind gusts) out to medium-range lead times, recent studies have assessed the value of convection-permitting ensembles relative to convection-parameterizing ensembles, using ML to derive hazard guidance from both \citep{hosek2026,sobash2026}. However, as neither study evaluated non-ML-based guidance from the convection-parameterizing ensemble, these works do not reveal whether ML changes the relative value of the two model types. In this work, we address this question for hourly short-range (up to \SI{48}{\hour}) probabilistic forecasts of lightning-defined thunderstorm occurrence.

We use pairs of convection-permitting and convection-parameterizing ensemble forecasts from the Icosahedral Nonhydrostatic (ICON) model \citep{Zaengl2015} of the German Meteorological Service (DWD), initialized daily at 00~UTC from 1 June to 31 August 2025 and extending to \SI{48}{\hour}. ML-based guidance is obtained from the convection-permitting forecasts with the Signature-Based Approach of Identifying Lightning Activity using Machine Learning (SALAMA)~1D model \citep{vahidyousefnia2025}, referred to as SALAMA-D2 in what follows. For the convection-parameterizing forecasts, we develop an analogous model, SALAMA-EU, which we train on the ICON-DREAM reanalysis \citep{dwd2025dream}. Non-ML-based guidance for both forecasts is obtained by postprocessing the LPI with a neighborhood method. All systems predict the same event, defined from observations of the Lightning Detection Network (LINET; \citealp{Betz2009}). For thunderstorm forecasting over Germany, we thereby quantify the added value of an operational convection-permitting model compared with a convection-parameterizing model, and how this added value changes with ML-based postprocessing.

The forecast datasets, the thunderstorm models, and the verification methods are described in \cref{sec:methodology}. In \cref{sec:results}, we first assess to what extent the skill of SALAMA-EU on reanalysis carries over to forecasts and check with an interpretability study whether SALAMA-EU has learned physically plausible relations. We then compare the four forecasting systems as a function of forecast hour. \Cref{sec:discussion} discusses the results and suggests future work.

\section{Methodology}
\label{sec:methodology}

\subsection{Operational NWP forecasts}
\label{sec:nwp}
Thunderstorm guidance is derived from operational forecasts of two ICON-based ensemble prediction systems (EPSs) of DWD (\cref{tab:datasets}; \citealp{dwdicon2025}). Both are initialized daily at 00~UTC from 1 June to 31 August 2025, and we use forecasts up to \SI{48}{\hour} in hourly steps.

\begin{figure}[htbp]
	\centering
	\includegraphics[width=\columnwidth]{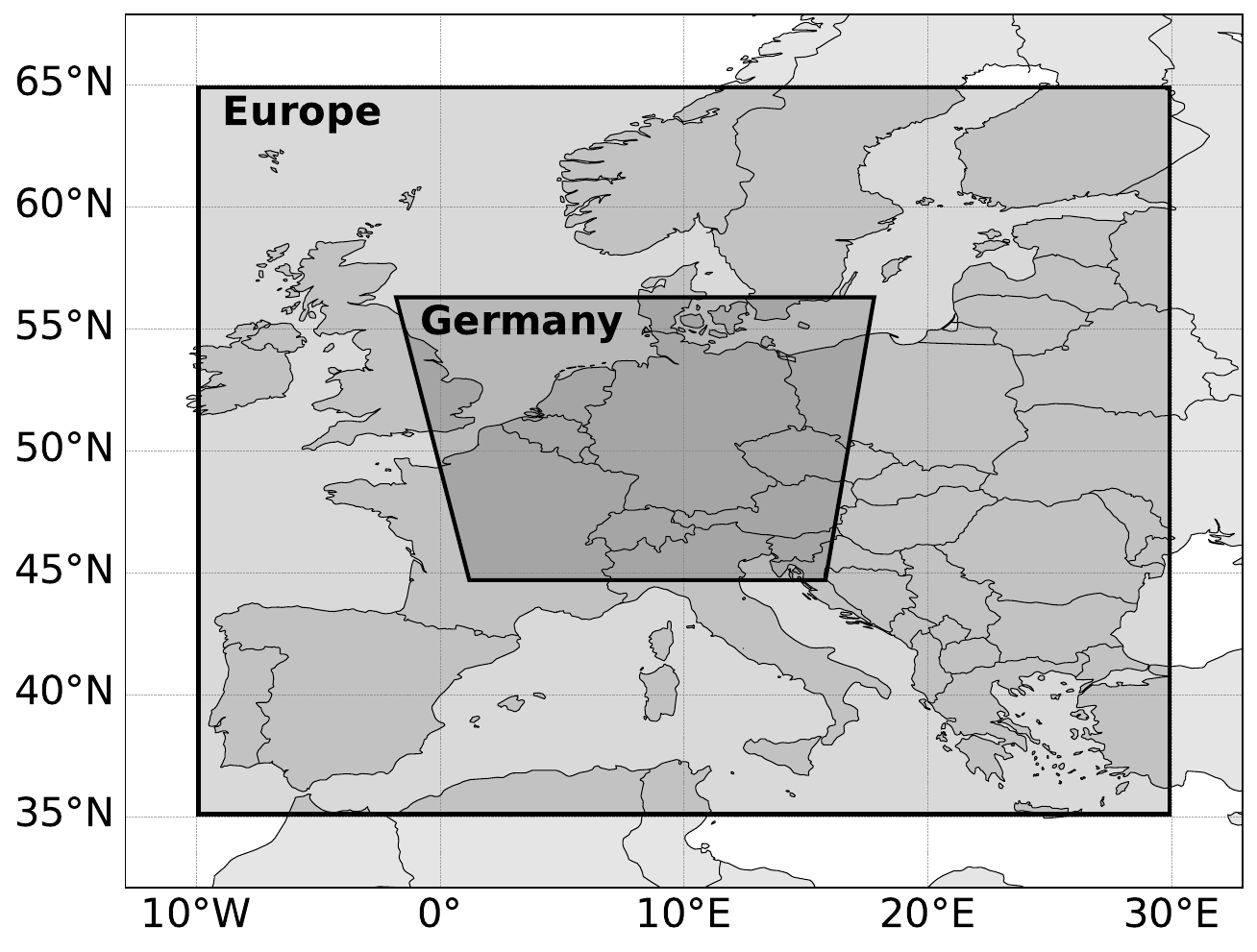}
	\caption{Domains defined in this work. We train SALAMA-EU on ``Europe'', where convection-parameterizing forecasts and reanalysis are available. We compare SALAMA-EU performance to SALAMA-D2 over ``Germany'', where convection-permitting forecasts are available.  Lightning observations are available everywhere in ``Europe''. Note that ``Europe'' is smaller than the ICON-EU-EPS nest, while ``Germany'' covers more area than just the country of Germany.}
	\label{fig:study_region}
\end{figure}

The convection-parameterizing ICON-EPS is a global ensemble model with \SI{26}{\kilo\meter} grid spacing, 40 members, and 120 vertical levels. Over the European domain, the model has a nest, referred to as ICON-EU-EPS, with \SI{13}{\kilo\meter} grid spacing, and 74 vertical levels extending up to \SI{22.4}{\kilo\meter} above ground. Its initial conditions are provided by DWD's global ensemble data assimilation, a 40-member localized ensemble transform Kalman filter (LETKF) cycled every \SI{3}{\hour} \citep{dwdicon2025}. We restrict our study to the domain ``Europe'' (\cref{fig:study_region}), which is limited by the coverage of our lightning observations and spans \ang{-9.9} to \ang{29.9} in longitude and \ang{35.1} to \ang{64.9} in latitude. The entire domain lies inside the ICON-EU-EPS nest.

The convection-permitting ICON-D2-EPS is a limited-area model covering Germany and parts of the neighboring countries with \SI{2}{\kilo\meter} grid spacing, 65 vertical levels up to \SI{20.7}{\kilo\meter}, and 20 members. Its boundary conditions come from ICON-EU-EPS. Its initial conditions are provided by the LETKF-based data assimilation system KENDA \citep[Kilometer-scale Ensemble Data Assimilation,][]{Schraff2016}, which, in contrast to the data assimilation for ICON-EU-EPS, assimilates radar data \citep{Stephan2008,dwdicon2025}. We remove about \SI{80}{\kilo\meter} at the borders of ICON-D2-EPS domain to reduce boundary effects, which yields the domain ``Germany'' (\cref{fig:study_region}; polygon coordinates in \citealp{vahidyousefnia2025}).

All data are kept on the native triangular ICON grids.  When comparing the two NWP systems, we crop the ICON-EU-EPS forecasts to ``Germany'' as well for a common evaluation domain. Within that region, probabilistic guidance from ICON-D2-EPS was upscaled to the coarser ICON-EU-EPS grid to allow for a grid cell by grid cell comparison. Details on the upscaling procedure are provided in \cref{sec:salama_d2}.
\begin{table*}[htbp]
    \centering
    \caption{NWP forecasts from which thunderstorm guidance is derived. Both models have been initialized daily at 00~UTC from 1 June to 31 August 2025, with forecasts extending to \SI{48}{\hour} in hourly steps.}
    \begin{tabular}{lll}
    \toprule
            & ICON-EU-EPS & ICON-D2-EPS \\
    \midrule
        Deep convection parameterization & Tiedtke--Bechtold \citep{Bechtold2008,Bechtold2014}  & explicit \\
        Ensemble size & 40 members & 20 members\\
        Horizontal grid spacing & \SI{13.2}{\kilo\meter} (R03B07) & \SI{2.1}{\kilo\meter} (R19B07) \\
        Cropped to domain & ``Europe'' & ``Germany'' \\
        No. of grid cells within domain & \num{53178} (\num{8651} within ``Germany'') & \num{349751} \\
        No. of vertical levels & 74 & 65  \\
        Vertical extent (from ground) & \SI{22.4}{\kilo\meter} & \SI{20.7}{\kilo\meter}\\
    \bottomrule
    \end{tabular}
    \label{tab:datasets}
\end{table*}

\subsection{Lightning observations}
\label{sec:lightning}
As ground truth for training and verification, we use lightning observations from LINET \citep{Betz2009}. LINET is a ground-based network that locates individual strokes from the time of arrival of their signals at several stations, with a detection efficiency above \SI{95}{\percent} and an average location accuracy of \SI{150}{\meter}. Observations are available throughout the ``Europe'' domain. We do not distinguish between cloud-to-ground and intracloud strokes.

Following \citet{vahidyousefnia2025}, a pair of a grid cell and a full hour is labeled as thunderstorm occurrence if at least one stroke occurs within a radius of \SI{15}{\kilo\meter} (great-circle distance on the ICON sphere with radius \SI{6371.229}{\kilo\meter}) and within a \SI{1}{\hour} interval centered on the hour.

\begin{figure}[htbp]
    \centering
    \includegraphics[width=\columnwidth]{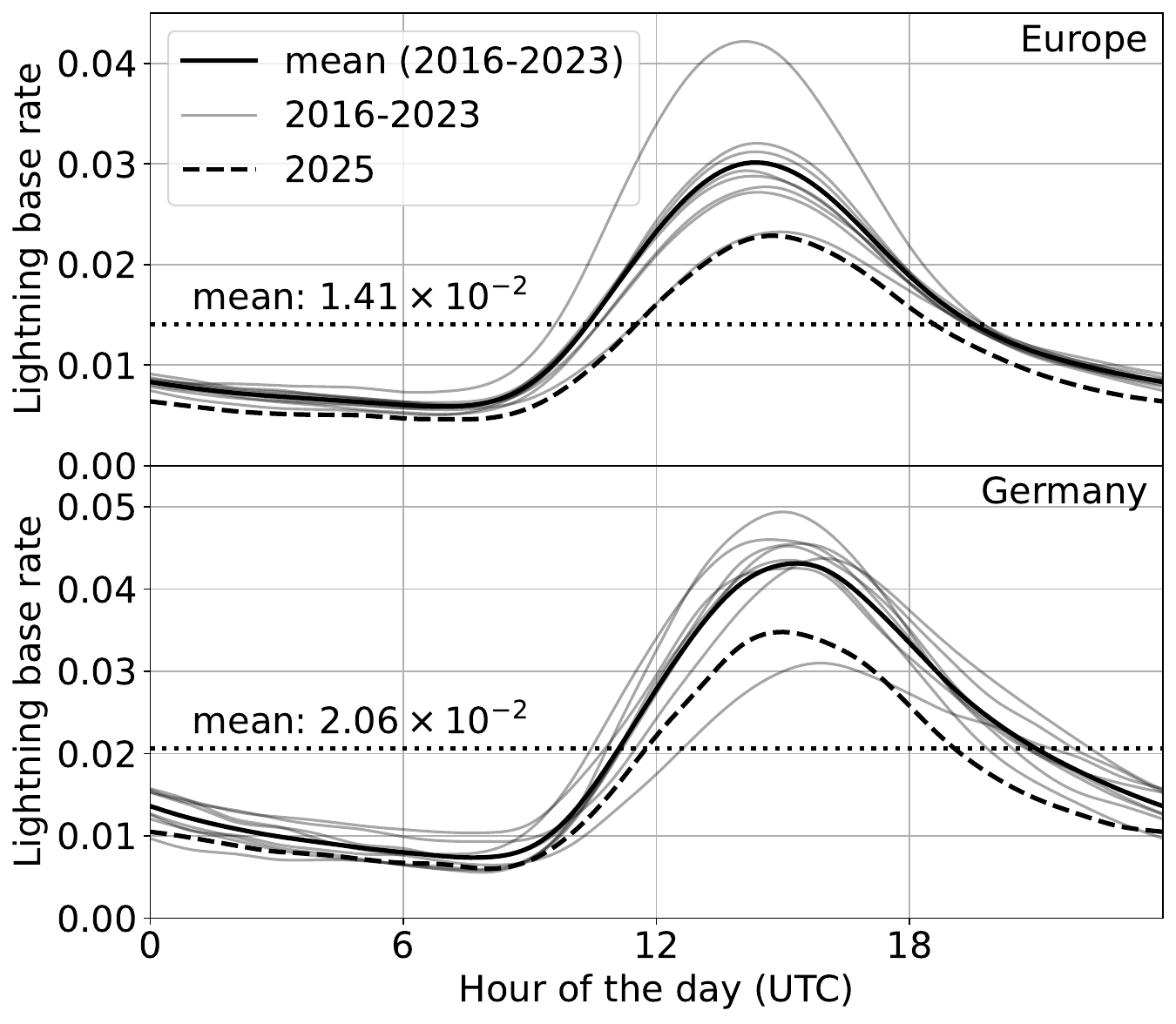}
    \caption{Base rates of lightning occurrence between 1 June and 31 August as a function of the hour of the day, for the ``Europe'' (top) and ``Germany'' (bottom) domains. Thin gray lines show individual years 2016--2023, the thick black line their mean, and the dashed line 2025. Dotted lines denote the mean over all hours for 2016--2023. The aggregation criteria defined in the main text were applied.}
    \label{fig:lightning_base_rates}
\end{figure}

\Cref{fig:lightning_base_rates} shows the resulting summertime lightning base rate (climatological fraction of samples labeled as thunderstorm occurrence) as a function of the hour of the day for both domains, separately for 2016--2023 (the training period of SALAMA-EU) and for 2025 (the evaluation period). Averaged over all hours, the 2016--2023 base rate amounts to about \SI{1.4}{\percent} in ``Europe'' and \SI{2.1}{\percent} in ``Germany''. In ``Europe'', it is lowest around 07~UTC and highest at 14~UTC; over ``Germany'', the diurnal cycle is shifted to later by about \SI{1}{\hour}. In both domains, the 2025 base rates are lower than in most previous years, which may affect the generalization of ML models trained on earlier years. We return to this in \cref{sec:results}.

\subsection{Non-ML-based thunderstorm guidance using the LPI}
\label{sec:lpi}
Non-ML-based guidance is derived from the Lightning Potential Index (LPI; \citealp{Yair2010,Lynn2010}). The LPI is a widely used \citep[e.g.,][]{Brisson2021,Mortelmans2023} derived variable that quantifies the potential for noninductive charge separation, and hence lightning. It is defined as the volume average
\begin{align}
    \text{LPI} = V^{-1} \int_{z_{T=\SI{0}{\celsius}}}^{z_{T=\SI{-20}{\celsius}}} \mathrm{d}z \, \iint_{\text{cell}}\mathrm{d}x \, \mathrm{d}y \, \epsilon \, w^2, \label{eq:LPI}\\
    \intertext{with}
    \epsilon = \frac{2\sqrt{Q_\text{i} q_\text{l}}}{Q_\text{i} + q_\text{l}}, \quad \text{and} \quad
    Q_\text{i} = q_\text{g}\left(\frac{\sqrt{q_\text{s} q_\text{g}}}{q_\text{s}+q_\text{g}}+ \frac{\sqrt{q_\text{i} q_\text{g}}}{q_\text{i} + q_\text{g}}\right),
\end{align}
where $w$ denotes vertical velocity, $V$ the integration volume, and $q_\text{l}, q_\text{g}, q_\text{s}, q_\text{i}$ the mixing ratios of liquid water, graupel, snow, and ice, respectively. The LPI thus corresponds to the average specific updraft energy (\si{\joule\per\kilo\gram}) in the charge separation region of a grid-cell column, weighted by a factor that depends on the hydrometeors.

\Cref{eq:LPI} is intended for convection-permitting models and is implemented as such in ICON-D2-EPS. In ICON-EU-EPS, $w$ and the hydrometeor mixing ratios are estimated from the deep convection scheme \citep{schroeder2022}. We use the LPI\_MAX product of both models, i.e., the maximum LPI within the last \SI{60}{\minute}, available for each member on the native grid. In what follows, ``LPI'' refers to LPI\_MAX.

To obtain probabilities from the LPI, we use a neighborhood ensemble approach widely applied to convection-permitting ensembles \citep{schwartzsobash2017}. For ICON-D2-EPS, we first map the LPI field of each member onto the ICON-EU-EPS grid by max-pooling with a spherical kernel of radius $R=\SI{7.42}{\kilo\meter}$. This is the radius of a circle with the average ICON-EU-EPS grid-cell area \citep{dwdicon2025}, so that guidance for a given grid cell is derived from the same area in both models. Then, for both models, we binarize the LPI of each member and grid cell with a threshold and compute the ensemble mean of the binarized values. For a given grid cell, this yields the probability that the threshold is exceeded within a radius $R$. The optimal threshold for lightning guidance based on the target defined in \cref{sec:lightning} may differ between the two models. We choose each by maximizing the Brier skill score averaged over forecast hours 1--48 of the 2025 evaluation period (see the appendix), which yields \SI{36.0}{\joule\per\kilo\gram} for ICON-EU-EPS and \SI{1.9}{\joule\per\kilo\gram} for ICON-D2-EPS.
Note that since only a single parameter is tuned for each LPI-based model, the risk of overfitting to the evaluation data is minimal. We refer to the resulting LPI-based guidance from ICON-D2-EPS and ICON-EU-EPS as LPI-D2 and LPI-EU, respectively.

\subsection{ML-based thunderstorm guidance from the convection-permitting forecasts}
\label{sec:salama_d2}
Like the LPI, the SALAMA 1D model \citep{vahidyousefnia2025} processes NWP output grid cell by grid cell and member by member, using only the vertical profiles above a grid cell. Instead of a physically derived formula, however, it uses a deep neural network that learns the mapping from the data. For ICON-D2-EPS, the model ingests vertical profiles of ten variables at 65 levels (\cref{tab:input_fields}) and outputs a calibrated probability of thunderstorm occurrence. Unlike many other ML approaches \citep[e.g.,][]{sobashahijevych2025,Ukkonen2019}, it does not explicitly receive information on location, time of day, or season. The reason for feeding only the NWP data was to keep the ML model as simple as possible. This also keeps the ML model symmetric to our LPI-based model, which also operates only on vertical profiles of NWP output. We refer to the ML model trained on ICON-D2-EPS forecasts as SALAMA-D2.

SALAMA-D2 is a feedforward neural network with dense layers, except that the input layer is linked to the first hidden layer through sparse connections, which reduce the number of trainable parameters. During training, a shuffling mechanism permutes the order in which groups of input nodes are connected to the next layer. This was introduced to prevent the model from learning representations tied to the vertical grid and turned out to also reduce overfitting. SALAMA-D2 was trained on 0--2-h forecasts from the summers of 2021 and 2022. As the NWP model is initialized every three hours, these forecasts corresponded to the latest available forecast for each full hour, and allowed us to train with minimal NWP forecast uncertainty. We then validated and tested on 0--11-h forecasts from July and August 2023. The majority class (``no thunderstorm'') was randomly undersampled to obtain a balanced training set, whereas the validation and test sets were climatologically consistent. Since the training base rate $g'=1/2$ differs from the climatological base rate $g$, the raw model output $p'$ is transformed into a calibrated probability $p$ via the Bayes' theorem \citep{VahidYousefnia2024}. In terms of logits ($\text{logit}(p)\equiv \ln[p/(1-p)]$), the transformation rule between $p'$ and $p$ is given by
\begin{equation}
    \text{logit}(p) - \text{logit}(g) = \text{logit}(p') - \text{logit}(g').
    \label{eq:calibration}
\end{equation}

We apply SALAMA-D2 (version 2.0.0; \citealp{SALAMAv2}), including \cref{eq:calibration} with $g=\num{1.93e-2}$ and $g'=1/2$ as in the original paper, to each member and each of the \num{349751} grid cells of the ICON-D2-EPS grid. The member-wise probabilities are then mapped onto the ICON-EU-EPS grid with mean-pooling and the same spherical kernel as for the LPI. Finally, the member-wise probability fields are averaged over the ensemble. More sophisticated ways of using the ensemble information exist, such as feeding ensemble summary statistics like the mean, standard deviation, or quantiles to the ML model \citep[e.g.,][]{RaspLerch2018,Baumgartner2026}; we use the simplest one here.

\subsection{ML-based thunderstorm guidance from the convection-parameterizing forecasts}
\subsubsection{SALAMA-EU framework}
To obtain ML-based guidance from ICON-EU-EPS, we need a model in the same framework as SALAMA-D2. Applying SALAMA-D2 directly is not possible: the number of vertical levels differs, and graupel, an input of SALAMA-D2, is not available in ICON-EU-EPS. More importantly, SALAMA-D2 partly relies on patterns of ongoing convection \citep{vahidyousefnia2025}, which a convection-parameterizing model does not resolve. We therefore train a dedicated model, SALAMA-EU over the domain ``Europe'' (however, comparisons to SALAMA-D2 rely on samples from ``Germany'').

Just like for SALAMA-D2, we wish to train on samples with minimal forecast uncertainty. While we resorted to 0--\SI{2}{\hour} forecasts for SALAMA-D2, the same procedure is impractical for SALAMA-EU as DWD stores only the most recent 18 months of ICON-EU-EPS forecasts. As it turns out, training on forecasts is not needed at all because of the public availability of the hourly ICON-DREAM global reanalysis \citep{dwd2025dream}, from which we can extract a best guess on the atmospheric state for a given full hour. Training statistical models on (re)analyses and applying them to forecasts is the classical perfect-prognosis approach \citep{Klein1959,Wilks2011}, and ML-based thunderstorm models have been trained on the fifth-generation reanalysis of the European Centre for Medium-Range Weather Forecasts (ERA5; \citealp{Hersbach2020}) \citep{Ukkonen2019,radler2018} and applied to forecasts before \citep{battaglioli2023}.

The ICON-DREAM reanalysis dataset, which was already used to train the AICON ML weather model \citep{Goecke2026}, relies on the same data assimilation system as for the operational ICON system, with nearly operational quality. The dataset starts in January 2010 in hourly steps. In contrast to ERA5, ICON-DREAM is provided on the same triangular grid as ICON-EU-EPS. Its 120 vertical levels include the 74 levels of ICON-EU-EPS as the lowest levels. For a more detailed description of the dataset, we refer to \citet{Goecke2026}. We use eight summers (June--August 2016--2023), for which LINET observations are available, cropped to ``Europe''. Labels are defined as in \cref{sec:lightning}.

SALAMA-EU maps a sample of $N_\text{f}=9$ variables at $N_\text{z}=74$ levels to a probability of thunderstorm occurrence. The predictors (\cref{tab:input_fields}) are the 3D variables available both in ICON-DREAM and in ICON-EU-EPS up to \SI{48}{\hour}. Once trained, SALAMA-EU is applied to ICON-EU-EPS in the same way as SALAMA-D2 to ICON-D2-EPS: first, we apply the ML model to each member, and apply the correction \eqref{eq:calibration} with $g'=1/2$ and $g=\num{1.41e-2}$ (\cref{fig:lightning_base_rates}). Then we compute the ensemble mean. As the SALAMA-D2 guidance is mapped onto the ICON-EU-EPS grid, SALAMA-D2 and SALAMA-EU can be compared grid cell by grid cell. How well the reanalysis skill of SALAMA-EU carries over to forecasts is examined in \cref{sec:results_rea}.

\begin{table*}[htbp]
    \centering
    \caption{Input variables of SALAMA-EU, which is trained on ICON-DREAM reanalysis and applied to ICON-EU-EPS forecasts, and of SALAMA-D2 \citep{vahidyousefnia2025}, which was trained on ICON-D2-EPS forecasts and is applied here as is.}
    \begin{tabular}{lll}
    \toprule
            & SALAMA-EU & SALAMA-D2 \\
    \midrule
        Vertical levels & 74 & 65 \\
        Atmospheric variables & zonal velocity $u$ & zonal velocity $u$ \\
         & meridional velocity $v$ & meridional velocity $v$ \\
         & temperature $T$ & temperature $T$ \\
         & pressure $p$  & pressure $p$  \\
         & specific humidity $q$  & specific humidity $q$ \\
         & cloud water mixing ratio $q_\text{c}$ & cloud water mixing ratio $q_\text{c}$ \\
         & cloud ice mixing ratio $q_\text{i}$ & cloud ice mixing ratio $q_\text{i}$ \\
         & snow mixing ratio $q_\text{s}$ & graupel mixing ratio $q_\text{g}$ \\
         & rain mixing ratio $q_\text{r}$  & cloud cover $\text{CLC}$ \\
         & & vertical velocity $w$ \\
    \bottomrule
    \end{tabular}
    \label{tab:input_fields}
\end{table*}

\subsubsection{Training details}
\begin{figure}[htbp]
    \centering
    \includegraphics[width=\columnwidth]{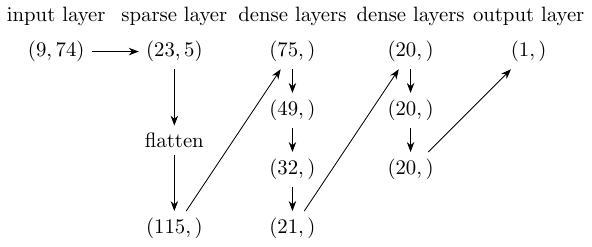}
    \caption{Shape of a sample during a forward pass in SALAMA-EU. The sparse layer has a sliding kernel size $k=8$, stride $s=3$, and output node number $h=5$ as in \citet{vahidyousefnia2025}. With 74 vertical levels, these settings yield 23 groups of sparse connections, compared with 20 groups for the 65 levels of SALAMA-D2 (their Fig.~2). SALAMA-EU therefore has slightly more nodes after the flattened sparse layer and in each of the following three layers. Input fields are scaled to order 1. Rectified linear units are used as activation functions after the flattened sparse layer and each dense layer, and a sigmoid function maps the output to the interval $(0,1)$. SALAMA-EU has \num{24413} trainable parameters (SALAMA-D2: \num{21326}).}
    \label{fig:forward_pass}
\end{figure}

SALAMA-EU uses the same architecture as SALAMA-D2, including the sparse connections and the shuffling mechanism, adapted only to the different numbers of variables and levels. \Cref{fig:forward_pass} shows the shape of a sample as it passes through the network.

The training, validation, and test sets are drawn from the summer months (June--August) of ICON-DREAM (\cref{tab:ML_datasets}). The years 2016--2023 are used for training and validation, and 2025 for independent testing. Within the training years, the first 6 days of each month form the validation set and the remaining days the training set, which gives roughly the 4:1 split of \citet{vahidyousefnia2025}. Days are defined to start at 07~UTC, the hour of minimum lightning base rate in ``Europe'', to reduce the risk of nighttime thunderstorms from training days leaking into the validation period.

Each sample consists of a reanalysis profile of shape $(N_\text{f}, N_\text{z})$ and the corresponding lightning label (1: lightning, 0: no lightning). Using all available data for training and validation would have been computationally expensive. We therefore randomly sample from the archive, drawing a random hour from the respective period and a random grid cell from ``Europe'', fetching the sample and label, and repeating until the target size is reached. For the training set, as for SALAMA-D2, we undersample the majority class by rejecting majority-class samples once they make up half of the set. The training set comprises \num{409600} samples, the size at which validation skill started to saturate in preliminary runs (not shown), and roughly equals the size of the SALAMA-D2 training set, although the latter spanned only two summers. The validation set is four times smaller. To correct for the probability shift introduced in the training set, we apply \cref{eq:calibration} with $g=\num{1.41e-2}$ (\cref{fig:lightning_base_rates}) and $g'=1/2$ for all evaluations.
\begin{table*}[htbp]
    \centering
    \caption{ICON-DREAM reanalysis datasets used for training, validation, and testing of SALAMA-EU. Each dataset consists of samples of shape $(9, 74)$, i.e., the variables listed in \cref{tab:input_fields} for a given grid cell at all levels, and their labels. Training and validation sets are populated by randomly drawing times and grid cells from the ``Europe'' domain until the target size is reached. For the training set, rejection sampling is used to achieve class balance (see main text).}
    \label{tab:ML_datasets}
    \begin{tabular}{lccc}
        \toprule
         & Training set & Validation set & Test set \\
         \midrule
        Time period & June--August, 2016--2023  & June--August, 2016--2023  & June--August, 2025 \\
         & days 7--end of each month &  days 1--6 of each month &  all days of each month\\
         Class imbalance & 1:1 & Climatologically consistent & Climatologically consistent \\
        Dataset size & \num{409600} samples & \num{102400} samples & all available data \\
        \bottomrule
    \end{tabular}
\end{table*}

We train the model by minimizing binary cross-entropy on the training set for 500 epochs and track the validation loss after each epoch. After a 500-epoch run, the epoch with the minimum validation loss is selected. Hyperparameters are chosen by a grid search (\cref{tab:hyperparameters}) with 20 independent trainings per combination; we keep the training run with the lowest validation loss at its selected epoch. Training was only mildly sensitive to the choice of hyperparameters: the best and worst combinations differed by about \SI{3}{\percent} in minimum validation loss.
\begin{table}[htbp]
    \centering
    \caption{Hyperparameter settings used during SALAMA-EU training. The values selected by the exhaustive grid search are printed in bold face. For each combination, we performed 20 independent trainings with different initial weights.}
    \label{tab:hyperparameters}
    \begin{tabular}{ll}
    \toprule
        Hyperparameter & Value \\
    \midrule
        Batch size & 32, 64, 128, \textbf{256}\\
        Hidden layer activation fct. & Rectified linear unit \\
        Output layer activation fct. & Sigmoid \\
        Loss function & Binary cross entropy \\
        Optimizer & AdamW\\
        Learning rate & \num{e-3}\\
        Weight decay & 0, \textbf{\num{e-3}}, \num{5e-3} \\
        No. of training epochs & 500 \\
        No. of trainings & 20 \\
    \bottomrule
    \end{tabular}
\end{table}

\subsection{Verification methods}
\label{sec:verification}
All systems produce probabilities, which we verify with the Brier skill score (BSS) and its resolution (RES) and reliability (REL) components \citep{Murphy1973}. The BSS compares the Brier score (BS) of a forecast to that of a reference forecast:
\begin{align}
    \text{BS} &= \frac{1}{N}\sum_{k=1}^{N}\left(p^{(k)} -o^{(k)}\right)^2,\\
    \text{BSS} &= 1-\frac{\text{BS}}{\text{BS}_\text{ref}},
\end{align}
where $p^{(k)}$ and $o^{(k)}$ denote the forecast probability and binary label of sample $k$, and $N$ is the number of forecast samples in the test set. The reference forecast used in this work is the lightning base rate $g$, either within the entire given verification dataset, or grouped by forecast hour or hour of the day in the case of hourly scores.

For RES and REL, we partition the probability range $[0,1]$ into $N_\text{b}$ equidistant bins. For each bin $i\in\{1,\dots, N_\text{b}\}$, we compute the observed relative frequency $\overline{o}_i$, the mean forecast probability $\overline{p}_i$, and the number of samples $N_i$, which yields
\begin{align}
    \text{RES} \equiv &\sum_{i=1}^{N_\text{b}} \text{RES}_i, \qquad \text{REL} \equiv \sum_{i=1}^{N_\text{b}} \text{REL}_i,\\
    \intertext{where}
    \text{RES}_i &= \frac{1}{g(1-g)} \frac{N_i}{N}(\overline{p}_i-g)^2,\\
    \text{REL}_i &= \frac{1}{g(1-g)} \frac{N_i}{N}(\overline{p}_i-\overline{o}_i)^2,\\
    \intertext{such that, up to discretization errors due to finite bin sizes \citep{Stephenson2008},}
    \text{BSS} &= \text{RES} - \text{REL}. \label{eq:BSS_decomposition}
\end{align}
Here, the uncertainty term $g(1-g)$ is absorbed into RES and REL. We use $N_\text{b}=10$. REL measures calibration, i.e., the agreement between forecast probabilities and observed frequencies. RES measures the ability to discriminate between events and non-events and does not depend on calibration. Other measures, such as the area under the precision--recall curve, could equally be used for discrimination. We complement these scores with attributes diagrams, which show the calibration curve ($\overline{o}_i$ against $\overline{p}_i$), the refinement distribution (histogram of $N_i$), and ``no skill'' lines that indicate which bins contribute positively to the BSS.

Where appropriate, the significance of skill differences is assessed by bootstrap resampling with daywise blocking \citep{Hamill1999}. Applying the four systems (SALAMA-D2, LPI-D2, SALAMA-EU, LPI-EU; \cref{sec:comparison}) within ``Germany'' yields a forecast dataset of shape $(92, 48, \num{8651}, 4)$: 92 initialization days, 48 forecast hours, \num{8651} ICON-EU-EPS grid cells, and 4 systems. We generate \num{10000} bootstrap resamples, each by drawing 92 initialization days with replacement. For each pair of systems and forecast hour, we compute the score difference for every resample and report the symmetric \SI{90}{\percent} confidence interval.

\section{Results}
\label{sec:results}
\subsection{SALAMA-EU forecast skill}
\label{sec:results_rea}
We first evaluate SALAMA-EU on unseen ICON-DREAM reanalysis and assess to what extent its skill carries over to ICON-EU-EPS forecasts. To this end, we apply SALAMA-EU to the 1--48-h ICON-EU-EPS forecasts (\cref{tab:datasets}) and to reanalysis valid at the same times, in the ``Europe'' domain, in three evaluation modes:
\begin{enumerate}[label=(\roman*)]
    \item ``reanalysis'': SALAMA-EU applied to the (deterministic) ICON-DREAM reanalysis.
    \item ``single-member'': SALAMA-EU applied to a single ICON-EU-EPS member. This mode isolates the reanalysis-to-forecast generalization error in a quasi-deterministic setting, separately from the effect of ensemble averaging.
    \item ``ensemble-mean'': SALAMA-EU applied to each ICON-EU-EPS member, followed by the ensemble mean in each grid cell.
\end{enumerate}

Since SALAMA-EU was trained on samples from all hours of the day without time information, we first pool the scores over all hours of a forecast day (\cref{tab:reanalysis_skill_day1_day2}). On reanalysis, RES is much larger than REL, i.e., calibration errors affect the BSS only slightly. For a single forecast member, the BSS drops by about \SI{25}{\percent} on day 1 and to half of the reanalysis value on day 2. This is mostly due to lower RES, likely reflecting increasing forecast uncertainty, but REL also degrades. For the ensemble mean, the scores are close to the reanalysis scores. On day 1, the ensemble-mean RES even exceeds the reanalysis RES. On day 2, the ensemble-mean RES is only about \SI{15}{\percent} lower than on reanalysis. The ensemble-mean REL does not differ significantly from the reanalysis REL. 
\begin{table*}[htbp]
    \caption{SALAMA-EU skill on ICON-DREAM reanalysis, on a single ICON-EU-EPS member, and as ensemble mean over all ICON-EU-EPS members, for the ``Europe'' domain from 1 June to 31 August 2025. Scores are pooled over forecast days. Reanalysis scores are computed at the same valid times as the forecasts, so day 1 and day 2 differ only by sampling. Error bars denote the symmetric \SI{90}{\percent} confidence interval. RES and REL were computed with $N_\text{b}=10$ bins; the corresponding discretization error causes BSS to differ slightly from RES$-$REL \citep{Stephenson2008}.}
    \label{tab:reanalysis_skill_day1_day2}
    \centering
    \newcommand{\ind}{\hspace{2mm}}
    \begin{tabular}{lcccccc}
\toprule
Score & reanalysis (i) & single-mem. (ii) & ens.-mean (iii) & (i)$-$(ii) & (i)$-$(iii) & (ii)$-$(iii) \\
\midrule
\multicolumn{7}{l}{\textit{Day 1 (forecast hours 1--24)}} \\
\ind BSS & $0.154_{-0.007}^{+0.007}$ & $0.113_{-0.006}^{+0.006}$ & $0.164_{-0.006}^{+0.006}$ & $\phantom{-}0.041_{-0.005}^{+0.005}$ & $-0.010_{-0.004}^{+0.004}$ & $-0.051_{-0.003}^{+0.003}$ \\[2pt]
\ind RES & $0.143_{-0.006}^{+0.007}$ & $0.104_{-0.005}^{+0.005}$ & $0.151_{-0.006}^{+0.007}$ & $\phantom{-}0.038_{-0.004}^{+0.004}$ & $-0.008_{-0.003}^{+0.003}$ & $-0.047_{-0.004}^{+0.003}$ \\[2pt]
\ind REL & $0.004_{-0.001}^{+0.001}$ & $0.010_{-0.002}^{+0.002}$ & $0.005_{-0.001}^{+0.002}$ & $-0.005_{-0.002}^{+0.002}$ & $-0.001_{-0.002}^{+0.002}$ & $\phantom{-}0.005_{-0.003}^{+0.003}$ \\
\multicolumn{7}{l}{\textit{Day 2 (forecast hours 25--48)}} \\
\ind BSS & $0.153_{-0.007}^{+0.007}$ & $0.070_{-0.008}^{+0.008}$ & $0.136_{-0.006}^{+0.006}$ & $\phantom{-}0.083_{-0.006}^{+0.006}$ & $\phantom{-}0.017_{-0.005}^{+0.005}$ & $-0.066_{-0.006}^{+0.005}$ \\[2pt]
\ind RES & $0.142_{-0.006}^{+0.007}$ & $0.073_{-0.005}^{+0.005}$ & $0.118_{-0.007}^{+0.007}$ & $\phantom{-}0.069_{-0.005}^{+0.005}$ & $\phantom{-}0.024_{-0.005}^{+0.005}$ & $-0.045_{-0.004}^{+0.004}$ \\[2pt]
\ind REL & $0.004_{-0.001}^{+0.001}$ & $0.020_{-0.004}^{+0.004}$ & $0.002_{-0.001}^{+0.001}$ & $-0.016_{-0.004}^{+0.003}$ & $\phantom{-}0.002_{-0.002}^{+0.002}$ & $\phantom{-}0.018_{-0.005}^{+0.005}$ \\
\bottomrule
\end{tabular}
\end{table*}

\begin{figure*}[htbp]
    \includegraphics[width=\textwidth]{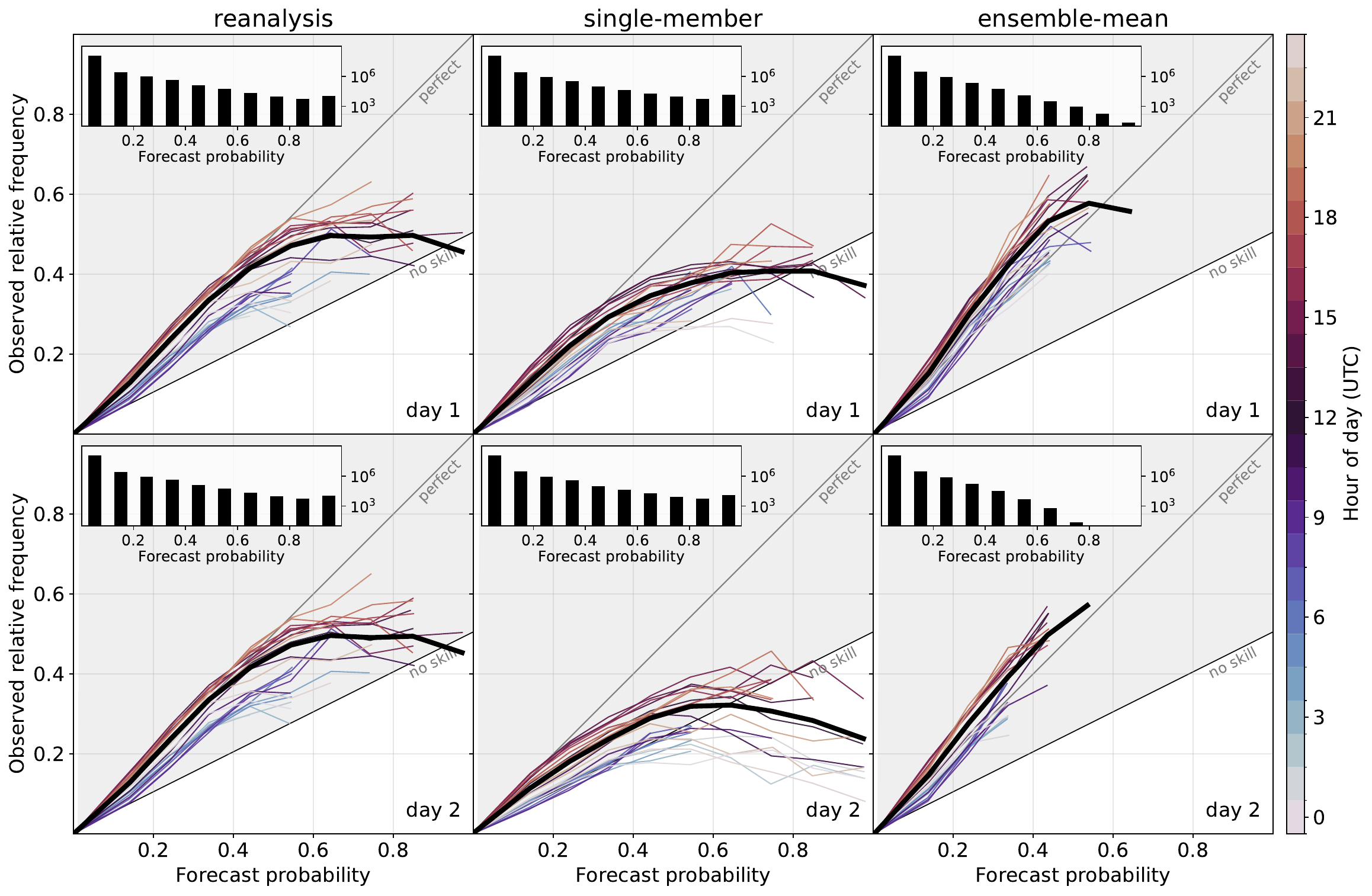}
    \caption{Attributes diagrams for SALAMA-EU applied to ICON-DREAM reanalysis, to a single member of ICON-EU-EPS, and as ensemble mean over all members of ICON-EU-EPS. Thick black calibration curves refer to samples pooled over a forecast day, the other curves to samples stratified by hour of the day. The refinement distributions refer to the pooled data. Calibration curves are cut off at high probabilities once the sampling uncertainty exceeds \num{0.2}.}
    \label{fig:reanalysis_attributes_diagram}
\end{figure*}

\Cref{fig:reanalysis_attributes_diagram} shows the corresponding attributes diagrams, including calibration curves stratified by hour of the day. On reanalysis, SALAMA-EU is well calibrated below \SI{50}{\percent} and increasingly overforecasts at higher probabilities. This may be due to the unusually low lightning base rates in summer 2025 compared with the training period (\cref{fig:lightning_base_rates}). Stratified by hour, calibration is also good for low to medium probabilities. The curves tend to overforecast slightly at night and in the early morning, when the 2025 base rates are lower than the hour-averaged climatological base rate, and to underforecast slightly in the afternoon. The highest probabilities are overforecast at all hours.

For a single forecast member, the behavior is largely the same as on reanalysis, except that the pooled calibration curve bends towards overforecasting already at about \SI{40}{\percent} on day 1 and \SI{30}{\percent} on day 2, in line with the REL values in \cref{tab:reanalysis_skill_day1_day2}. Only in the ensemble-mean mode does this bending disappear, and probabilities are reasonably calibrated throughout on both days. In return, sharpness is reduced.

\begin{figure*}[htbp]
    \includegraphics[width=\textwidth]{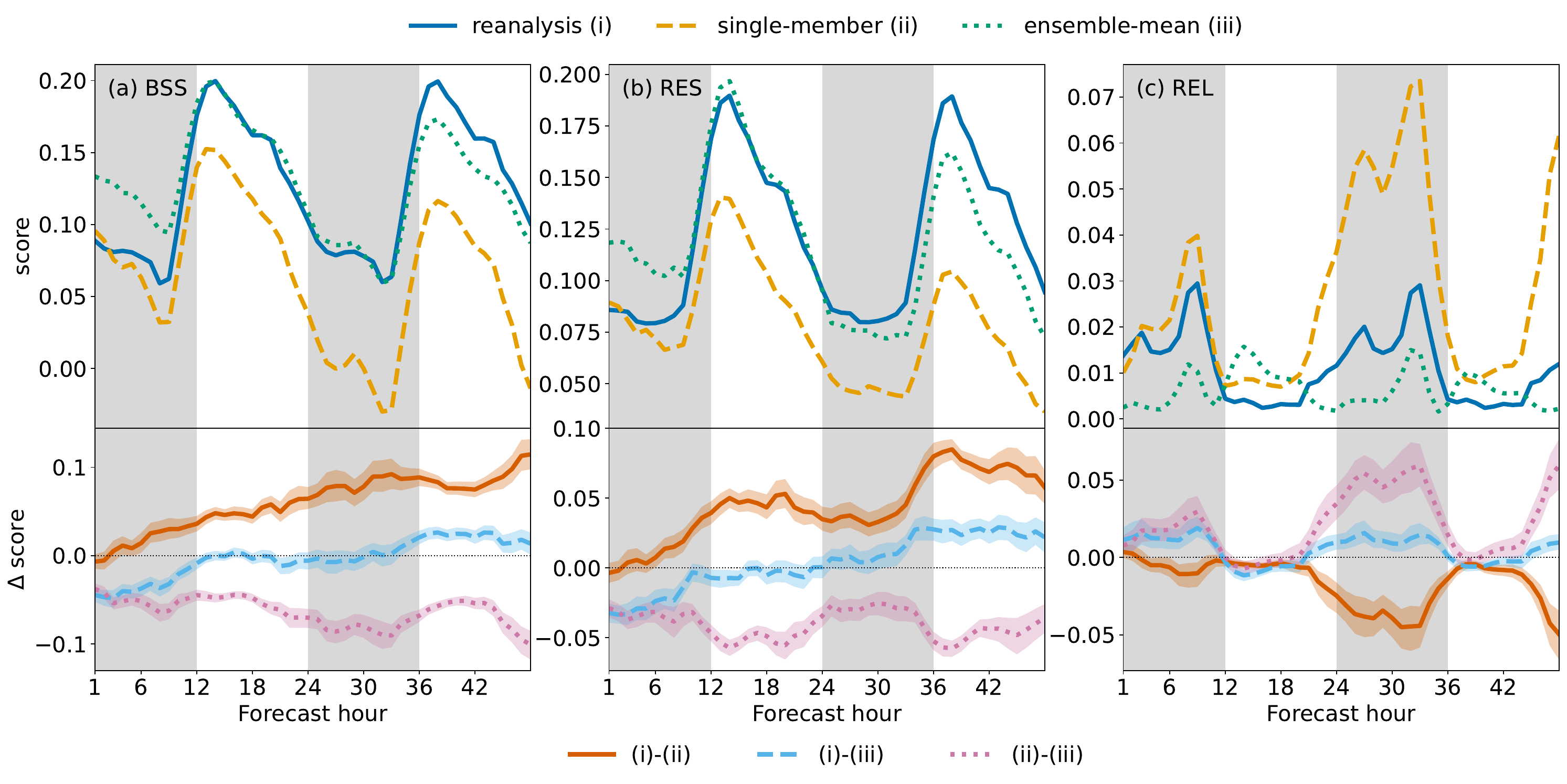}
    \caption{SALAMA-EU skill on ICON-DREAM reanalysis, on a single ICON-EU-EPS member, and as ensemble mean over all ICON-EU-EPS members, as a function of forecast hour, in terms of (a) BSS, (b) RES, and (c) REL. Forecasts are initialized daily at 00~UTC from 1 June to 31 August 2025 and cover the ``Europe'' domain; reanalysis is taken at the corresponding valid times. Lower panels show the score differences between pairs of evaluation modes, with shaded bands denoting the symmetric \SI{90}{\percent} confidence interval. Gray shading marks forecast hours valid between 00 and 12~UTC.}
    \label{fig:reanalysis_skill_leadtime}
\end{figure*}

\Cref{fig:reanalysis_skill_leadtime} shows BSS, RES, and REL as a function of forecast hour. The reanalysis BSS and RES display a strong diurnal cycle, with high values roughly coinciding with high lightning base rates. This is likely because the model is blind to the hour of the day. Providing the hour as input might reduce this dependence; we leave this for future work.

The single-member BSS is closest to the reanalysis BSS at short lead times and diverges with increasing lead time. This is due to RES decreasing steadily, likely because of growing forecast uncertainty, and to worse REL, especially at night. The ensemble-mean BSS exceeds the reanalysis BSS during the first night (forecast hours 1--12) and is only slightly outperformed by it after about forecast hour 34. Its REL remains comparable to the reanalysis REL at all forecast hours.  We conclude that the reanalysis skill of SALAMA-EU reasonably carries over to forecasts up to \SI{48}{\hour} when the ensemble-mean mode is used.

\subsection{Interpretability study for SALAMA-EU}
\label{sec:saliency}
To check whether SALAMA-EU has learned physically plausible relations, we perform a linear sensitivity analysis with saliency maps \citep{Simonyan2014,Li2022}, as for SALAMA-D2 \citep{vahidyousefnia2025}. To reduce computational cost, we use a climatologically consistent subsample of \num{102400} samples of the reanalysis test set (\cref{tab:ML_datasets}), drawn in the same way as the validation set, as in the original SALAMA-D2 study.

For an input sample $\bm{\xi} = (\xi_{ij})\in \mathbb{R}^{N_\text{f}\times N_\text{z}}$ with SALAMA-EU output $f(\bm{\xi})\in (0,1)$, the saliency is
\begin{equation}
    S_{ij}(\bm{\xi}) \equiv \frac{\partial f(\bm{\xi})}{\partial \xi_{ij}}.
    \label{eq:saliency}
\end{equation}
It measures how strongly the output responds to an infinitesimal perturbation of $\xi_{ij}$ and thus quantifies the importance of $\xi_{ij}$. To make saliencies comparable across variables and levels, each $\xi_{ij}$ is scaled with a background climatology. We then average over the top percentile of samples in terms of model output and take the absolute value, $|\langle S_{ij} \rangle|$, since we are interested only in the strength of the response, not its sign. For details, we refer to \citet{vahidyousefnia2025}.

\begin{figure}[htbp]
    \centering
    \includegraphics[width=\columnwidth]{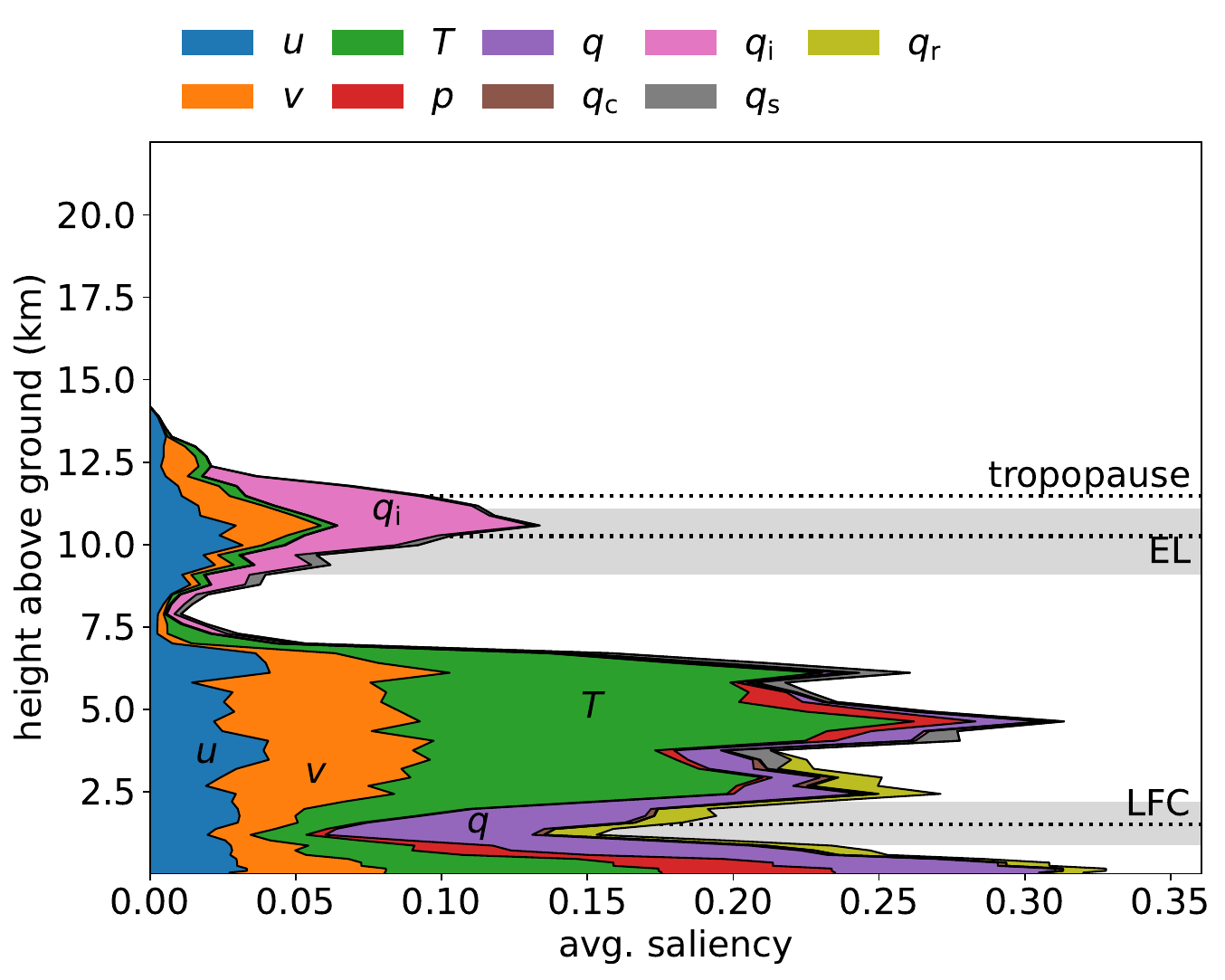}
    \caption{Vertical profiles of absolute saliency averaged over the top percentile of test set samples (in terms of model output). Saliencies of the input variables are stacked in the order of \cref{tab:input_fields}, so that each band shows the saliency of one variable as a function of height above ground. All saliency profiles are smoothed along height with a uniform kernel of \SI{1}{\kilo\meter} size. Dotted lines mark the tropopause and the level of free convection (LFC) and equilibrium level (EL) of a mixed-layer parcel; gray shading denotes the interquartile range of LFC and EL. The interquartile range of the tropopause is much smaller and not shown.}
    \label{fig:saliency_map}
\end{figure}

\Cref{fig:saliency_map} shows the resulting saliency map. Although SALAMA-EU receives inputs up to \SI{22.4}{\kilo\meter}, saliency drops to zero above the tropopause for all variables, consistent with thunderstorms being a tropospheric phenomenon. A strong midlevel peak is dominated by temperature and lies roughly between the level of free convection (LFC) and the equilibrium level (EL) of a mixed-layer parcel. This suggests a pattern related to buoyancy, similar to convective available potential energy (CAPE); the same pattern appeared in SALAMA-D2, where its relation to CAPE was shown \citep{vahidyousefnia2025}. A second, weaker peak at about \SI{10}{\kilo\meter}, just below the tropopause, is dominated by cloud ice, whose saliency vanishes at other levels, again as for SALAMA-D2. Upper-level cloud ice is produced from low-level moisture by the ICON-EU-EPS convection scheme, allowing SALAMA-EU to infer whether convection has been triggered in the model. Specific humidity is salient only in the lower half of the troposphere, consistent with the importance of low-level moisture, which controls convective inhibition (CIN). CIN is computed from the below-LFC profiles of temperature, pressure, and specific humidity, whose saliencies add up to a near-surface peak. Finally, the horizontal wind components are highly salient, as for SALAMA-D2. SALAMA-D2 was shown to associate southwesterly winds with high and northwesterly winds with low thunderstorm probabilities, reflecting the climatological propagation direction of thunderstorms over Germany. SALAMA-EU may have learned a similar relation. Alternatively, the model may have learned a pattern related to vertical wind shear. Understanding the origin of this pattern is left for future work. Overall, the saliency map consists mainly of physically plausible patterns. In addition, many aspects of the SALAMA-EU saliency map are at least qualitatively similar to patterns found for SALAMA-D2, which is noteworthy since convection is no longer explicitly resolved in the SALAMA-EU training samples.

\subsection{Skill comparison between postprocessed convection-permitting and convection-parameterizing forecasts}
\label{sec:comparison}
We now compare four forecasting systems: SALAMA-EU and SALAMA-D2 refer to the ML-based thunderstorm guidance from ICON-EU-EPS and ICON-D2-EPS, respectively, while we denote the corresponding LPI-based guidance by LPI-EU and LPI-D2. To the best of our knowledge, the two LPI-based systems have never been compared to each other on a common benchmark, let alone to ML-based guidance. We emphasize that all four systems predict the same target, i.e., lightning within \SI{15}{\kilo\meter} and \SI{1}{\hour} of the valid time, and are evaluated on the same grid cells in ``Germany'' at the same valid times. We assess discrimination with RES and calibration with attributes diagrams, rather than the BSS, which conflates the two. Since all forecasts are initialized at 00~UTC, forecast hour and hour of the day are tied, so that effects of increasing forecast uncertainty cannot be separated from those of the diurnal cycle.

\begin{figure}[htbp]
    \centering
    \includegraphics[width=\columnwidth]{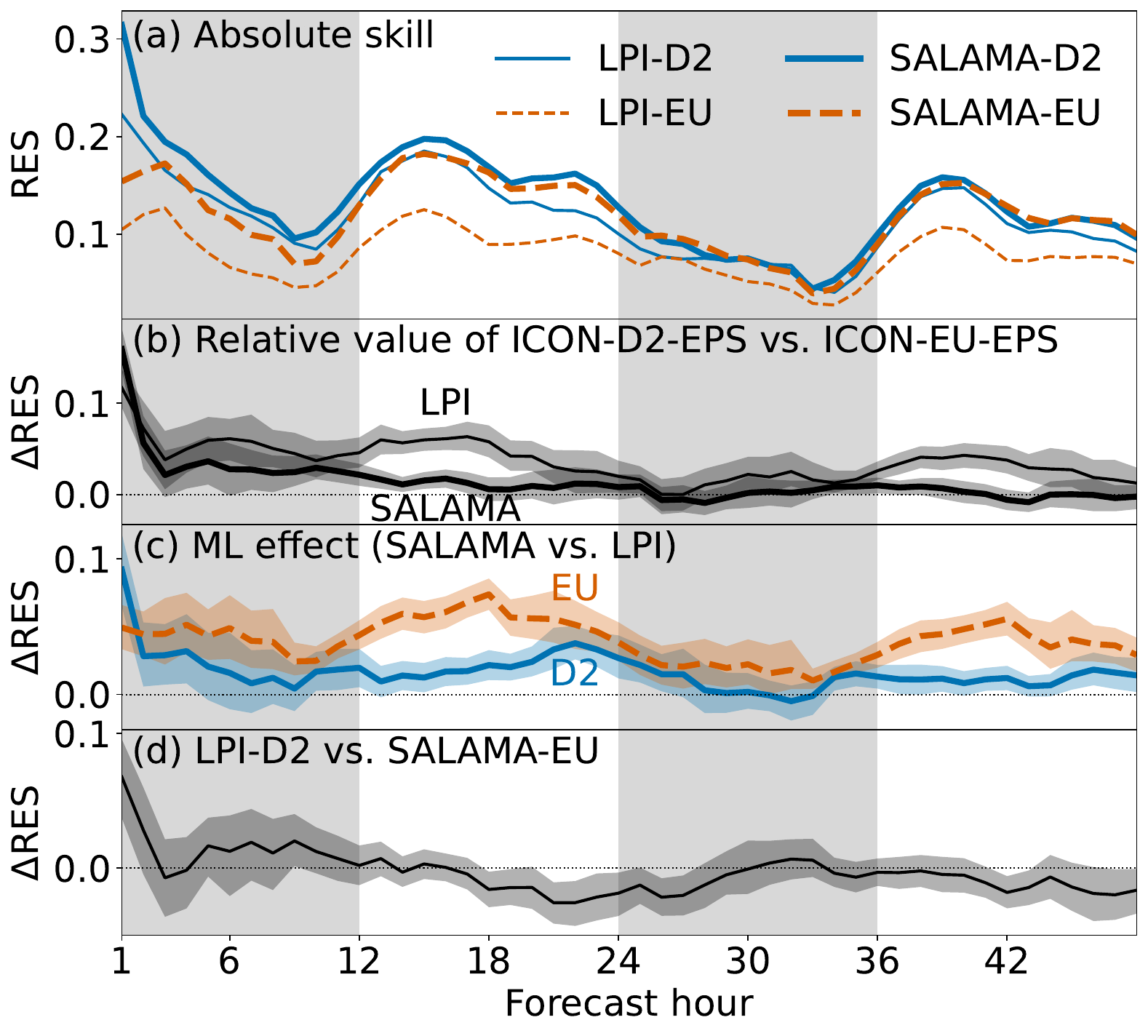}
    \caption{(a) RES of postprocessed ICON-D2-EPS (convection-permitting) and ICON-EU-EPS (convection-parameterizing) forecasts as a function of forecast hour, for the ``Germany'' domain. Forecasts were initialized daily at 00~UTC from 1 June to 31 August 2025. (b) RES difference between LPI-D2 and LPI-EU, and between SALAMA-D2 and SALAMA-EU. (c) RES difference between ML- and LPI-based systems for ICON-EU-EPS and ICON-D2-EPS. (d) RES difference between LPI-D2 and SALAMA-EU. Shaded bands denote the symmetric \SI{90}{\percent} confidence interval; gray shading marks forecast hours valid between 00 and 12~UTC.}
    \label{fig:d2_eu_skill_leadtime}
\end{figure}

\Cref{fig:d2_eu_skill_leadtime}a shows RES as a function of forecast hour; \cref{fig:d2_eu_skill_leadtime}b--d show RES differences between pairs of systems with \SI{90}{\percent} confidence intervals. LPI-EU has the lowest RES of all systems. Apart from a weak diurnal cycle, with higher skill at hours of higher lightning base rates, its RES is roughly constant with forecast hour. LPI-D2 has higher RES than LPI-EU at all forecast hours (\cref{fig:d2_eu_skill_leadtime}b). The difference is largest in the first three forecast hours. There are several possible reasons for this: firstly, small-scale initial condition errors grow rapidly and are expected to erode the benefit of the finer grid. Secondly, the analysis used to initialize the convection-permitting model relies on radar while the analysis for the convection-parameterizing model does not. Therefore, we expect the locations of convective events that were ongoing at initialization time to be hit more accurately by the convection-permitting model. A significant benefit persists at all forecast hours except the nighttime hours of day 2, and it is larger at hours of high lightning base rates. Since both systems use the same thunderstorm surrogate, this benefit likely results from the LPI input fields being estimated from the convection scheme, rather than being explicitly resolved. This is not surprising, since convection schemes are not specifically optimized to represent the ingredients of the LPI but the effect of subgridscale convection on the larger scales.

SALAMA-EU outperforms LPI-EU at all forecast hours (\cref{fig:d2_eu_skill_leadtime}c), with RES larger by about \SI{50}{\percent}. From forecast hour 3 on, SALAMA-EU is mostly competitive with LPI-D2 (\cref{fig:d2_eu_skill_leadtime}d), even though the latter is based on a convection-permitting model. SALAMA-D2 has the highest RES and is not significantly outperformed by any other system at any forecast hour. Its benefit over SALAMA-EU is largest in the first three forecast hours, likely due to the same reasons discussed for the LPI-based systems. Unlike for these, however, the benefit of SALAMA-D2 over SALAMA-EU shrinks steadily during day 1 and is statistically indistinguishable from zero from forecast hour 18 on. Beyond this point, the convection-permitting model adds no value for ML-based guidance. Compared with LPI-D2, SALAMA-D2 performs much better in the first two forecast hours. After that, however, the gain from ML is smaller for the convection-permitting than for the convection-parameterizing forecasts.

\begin{figure*}[htbp]
    \centering
    \includegraphics[width=\textwidth]{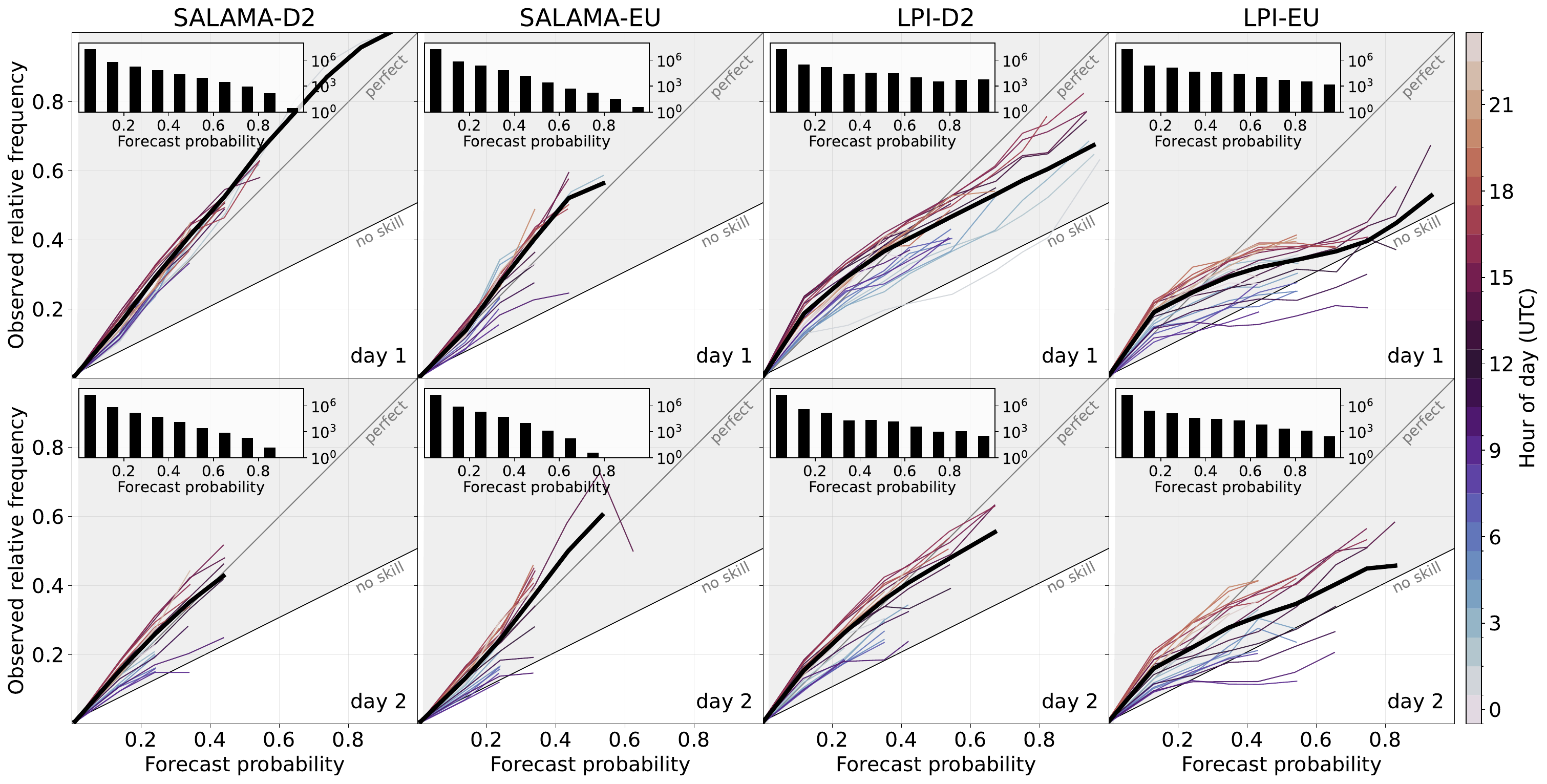}
    \caption{Attributes diagrams for SALAMA-D2, SALAMA-EU, LPI-D2, and LPI-EU for day 1 (top) and day 2 (bottom), for the ``Germany'' domain. Thick black calibration curves and refinement distributions refer to samples pooled over a forecast day, the other curves to samples stratified by hour of the day.}
    \label{fig:d2_eu_skill_attributes_diagram}
\end{figure*}

\Cref{fig:d2_eu_skill_attributes_diagram}  shows the attributes diagrams of the four systems. Recall that the LPI thresholds were chosen to maximize the BSS (\cref{sec:lpi}), which balances resolution and reliability. No further calibration was applied, to keep the comparison fair to the ML models, which are calibrated only through cross-entropy minimization and \cref{eq:calibration}. The LPI-based systems underforecast at low probabilities (below about \num{0.4} for LPI-D2 and \num{0.2} for LPI-EU) and overforecast at higher probabilities. This is more pronounced for LPI-EU, which also has lower resolution than LPI-D2 on day 1: observed frequencies reach about \num{0.5} for LPI-EU and \num{0.7} for LPI-D2. On day 2, both spread similarly. For both, the pooled calibration curve lies above the no-skill line at all probabilities. Stratified by hour, moderate probabilities are underforecast in the afternoon and overforecast in the early morning, when the 2025 base rates are higher and lower, respectively, than the hour-averaged climatological base rate.

The ML-based systems are better calibrated than the LPI-based systems for probabilities up to \num{0.2}, where most samples lie, and their calibration curves vary less with hour of the day, in particular on day 1. Above \num{0.2}, both ML-based systems underforecast slightly. Overall, the ML-based systems are slightly better calibrated than their LPI-based counterparts on both days. Calibration could likely be improved by providing the hour of the day as input to the ML models, or by hour-dependent LPI thresholds; we leave this for future work.

We close by commenting on why the ML-based models outperform the LPI-based systems. \citet{vahidyousefnia2025} argue that SALAMA-D2 relies on two categories of patterns. The first category pertains to regions of ongoing convection, in which precipitation is most intense and where most of the ice particles are produced. This category of patterns is useful for identifying convective storm centers. Conversely, the second category of patterns (e.g., low-level moisture, buoyancy) relates to the neighborhood of convective storm centers, where some CAPE remains to be released. \citet{vahidyousefnia2025} refer to the latter category as mesoscale, since the underlying fields (e.g., temperature, pressure) vary more slowly in the horizontal than the fine-grained hydrometeor variables, and refer to the former category as sub-mesoscale. The mesoscale patterns may allow SALAMA-D2 to account for NWP displacement errors of convective cores, whereas LPI-D2 relies only on sub-mesoscale patterns and performs worse as a result. As for SALAMA-EU, the similarity of its saliency map (\cref{fig:saliency_map} to the one found for SALAMA-D2, in particular its midlevel temperature peak and its tropopausal ice particle saliency, suggests that SALAMA-EU also relies on both pattern categories, which likely explains its skill gain compared to LPI-EU.

\section{Discussion and conclusions}
\label{sec:discussion}
Convection-permitting ensembles are expected to provide better thunderstorm guidance than convection-parameterizing ensembles, but at a higher computational cost. We asked whether ML-based postprocessing changes the relative value of the two. To this end, we compared hourly thunderstorm guidance over Germany for summer 2025 from ICON-D2-EPS and ICON-EU-EPS, each postprocessed with an ML model (SALAMA-D2 and SALAMA-EU) and with a neighborhood method based on the LPI. All four systems predict the same LINET-based target on a common grid. Additionally, to produce thunderstorm guidance at a grid cell, all models rely on the corresponding column of NWP data. SALAMA-EU was developed specifically for this work; we trained it on ICON-DREAM reanalysis to benefit from large data archives and from NWP samples with minimal forecast uncertainty.

Our main findings are as follows. First, the reanalysis skill of SALAMA-EU, quantified in terms of resolution, carries over to ensemble forecasts up to \SI{48}{\hour} when its member-wise output is averaged over the ensemble, whereas it degrades for a single member. The ensemble mean also improves the calibration of high probabilities at the expense of sharpness. Second, the saliency map of SALAMA-EU consists mainly of physically plausible patterns related to buoyancy, cloud ice, low-level moisture, and possibly the propagation direction of thunderstorms and shear. Third, with LPI-based guidance, the convection-permitting ensemble was more skillful (in terms of resolution) than the convection-parameterizing ensemble at nearly all forecast hours, except some nighttime hours of day 2. With ML-based guidance, its benefit was restricted to the first 18 forecast hours, after which both ensembles were equally skillful. This shift results mainly from SALAMA-EU performing much better than the LPI on the same forecasts; from forecast hour 3 on, it is competitive with LPI-D2 (\cref{fig:d2_eu_skill_leadtime}d). Hence, ML-based postprocessing was able to rescue forecast quality (in terms of resolution) from the finely resolved NWP model to the coarser NWP model that spans a larger spatial domain.  ML-based postprocessing also improved the convection-permitting guidance, mainly in the first few forecast hours, but less than for the convection-parameterizing guidance. For applications that require consistent thunderstorm guidance over large areas beyond the first forecast hours, ML-postprocessed convection-parameterizing ensembles are therefore a viable option.

Our study has limitations. Since all forecasts were initialized at 00~UTC, the effect of the diurnal cycle on skill cannot be separated from that of increasing forecast uncertainty. This would require forecasts from several initialization times, e.g., from the 6-hourly ICON-EU-EPS runs up to \SI{48}{\hour}, which would have quadrupled the forecast archive and was not feasible here. Moreover, we compared SALAMA with the postprocessing of a single thunderstorm surrogate variable. Another surrogate might have performed better than the LPI; we chose the LPI because it is designed for lightning and widely used. Its thresholds were tuned on the evaluation data, which favors the LPI-based systems, so that the advantages of SALAMA reported here are, if anything, conservative. Finally, the evaluation covers a single summer with an unusually low lightning base rate.

Two directions for future work seem promising. First, SALAMA-D2 could be retrained on a convection-permitting reanalysis such as ICON-FORCE \citep{Kelbch2026}, which would put both ML models on the same footing in terms of training data. Second, SALAMA has so far used only the vertical profile above a grid cell, because the training data of SALAMA-D2 were limited \citep{vahidyousefnia2025}. Large reanalysis archives should now allow for NWP-state-variable-based postprocessing models that also use information from neighboring grid cells, as is common for ML models based on surrogate variables \citep[e.g.,][]{sobashahijevych2025}. Depending on whether the inclusion of the neighborhood around a grid cell benefits convection-permitting and convection-parameterizing models by the same amount, the relative value of the two forecast types may change again.

\clearpage

\acknowledgments
The authors gratefully acknowledge the computational and data resources provided through the joint high-performance data analytics (HPDA) project ``terrabyte'' of the German Aerospace Center (DLR) and the Leibniz Supercomputing Center (LRZ). We thank Christoph Metzl for useful discussions on ML-related questions, and Arthur Grundner for providing feedback on an early version of this manuscript.

\availstatement
The training and validation datasets generated in this study for training SALAMA-EU will be made available on Zenodo prior to publication. The code for both ML-based and LPI-based models will be released on GitHub prior to publication. The ICON-DREAM global reanalysis is available from the DWD open data platform (\url{https://opendata.dwd.de/climate_environment/REA/ICON-DREAM-Global/}). The original simulation data from the ICON-D2-EPS and ICON-EU-EPS models are accessible through the corresponding DWD database (\url{https://www.dwd.de/EN/ourservices/pamore/pamore}). The LINET are proprietary and can be obtained from nowcast GmbH (\url{https://www.nowcast.de/en/}).

\appendix

\begin{figure*}[htbp]
\centering
\includegraphics[width=\textwidth]{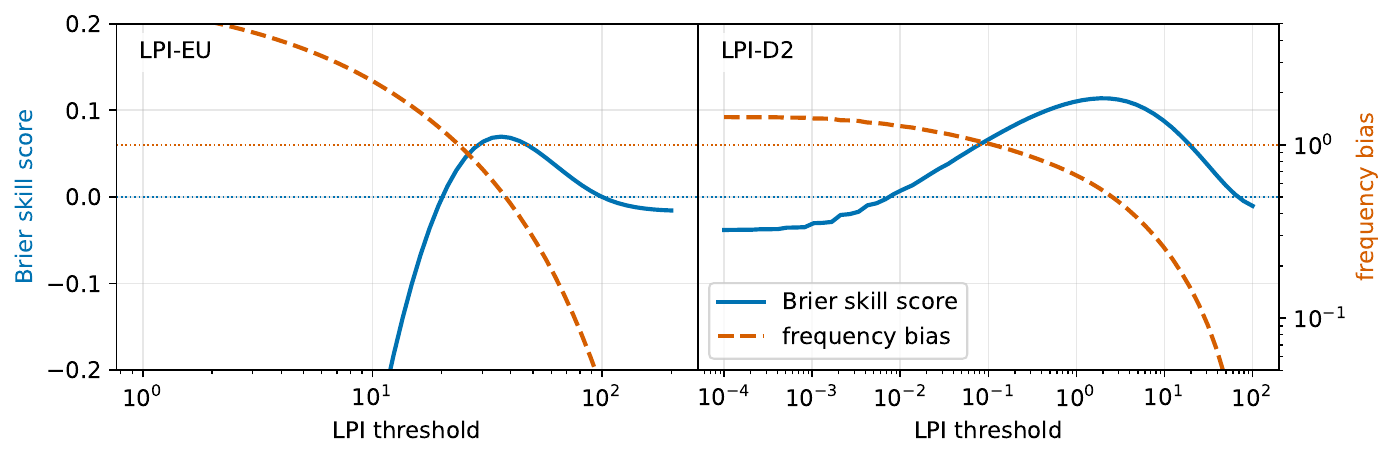}
\caption{BSS averaged over forecast hours 1--48 (solid) and frequency bias (dashed) as a function of the LPI threshold for LPI-EU (left) and LPI-D2 (right), based on forecasts from 1 June to 31 August 2025 in the ``Germany'' domain.}
\label{fig:lpi_thresh}
\end{figure*}

\appendixtitle{Optimal thresholds for LPI-based thunderstorm guidance}
\label{app:lpi}
The LPI-based guidance (\cref{sec:lpi}) requires one LPI threshold per NWP system. For a range of thresholds, we computed LPI-EU and LPI-D2 probabilities for all ICON-EU-EPS and ICON-D2-EPS forecasts of summer 2025 in the ``Germany'' domain (\cref{tab:datasets}), and the BSS for each forecast hour, averaged over forecast hours 1--48 (\cref{fig:lpi_thresh}). We use the thresholds that maximize this average BSS, i.e., \SI{36.0}{\joule\per\kilo\gram} for LPI-EU and \SI{1.9}{\joule\per\kilo\gram} for LPI-D2. \Cref{fig:lpi_thresh} also shows the frequency bias, defined here as the mean forecast probability divided by the observed base rate.  Since the thresholds are tuned on the evaluation data, the LPI-based systems are favored in the comparison with the ML-based systems.

\clearpage
\bibliographystyle{ametsocV6}
\bibliography{references}

\end{document}